# How Precisely Must We Observe to Use Haze as an Atmospheric Diagnostic?

Haixin Li[1], Chao He[1*], Sai Wang[1], Zhengbo Yang[1], Yingjian Wang[1], Xiao’ou Luo[1], Yu Liu[1], Sarah E. Moran[2,4], Cara Pesciotta[3], Sarah M. Hörst[3,4], Véronique Vuitton[5]

1. National Key Laboratory of Deep Space Exploration/School of Earth and Space Sciences, University of Science and Technology of China, Hefei 230026, China.
2. NHFP Sagan Fellow, NASA Goddard Space Flight Center, Greenbelt, MD 20771, USA.
3. Department of Earth and Planetary Sciences, Johns Hopkins University, Baltimore, MD, USA.
4. Space Telescope Science Institute, Baltimore, MD, USA.
5. Univ. Grenoble Alpes, CNRS, IPAG, 38000 Grenoble, France.

*Corresponding Author: Chao He (chaohe23@ustc.edu.cn)

**Keywords:** Photochemical hazes; Optical constants; Terrestrial exoplanets; Spectral degeneracy

## Abstract

Photochemical hazes are expected to be widespread in terrestrial exoplanet atmospheres and can strongly influence their observability. However, the wavelength-dependent optical behavior of such particles remains poorly mapped across terrestrial-relevant atmospheric regimes, limiting the interpretation of observed spectra. Here we derive the optical constants of haze analogues formed in $H_2O$- and $N_2$-dominated secondary atmospheres and implement them into forward models to quantify their effects on transit spectra. Benchmarking them against independent laboratory datasets shows that within a given compositional regime, haze spectra share similar features and produce comparable muting patterns, with differences in overall extinction level and fine structure. Haze particles produced in different atmospheric compositional regimes have more distinct optical constants, therefore affecting relevant spectra differently and potentially providing diagnostic features. This gas-haze-spectrum coupling therefore provides both an opportunity and a caution: it can help discriminate atmospheric scenarios, but it also introduces misinterpretation when physically relevant haze properties are not implemented. We then use JWST spectra of TRAPPIST-1e as an observational benchmark and conducted controlled synthetic experiments based on a reference spectrum with known atmospheric and haze properties. Although current observations of terrestrial exoplanets lack the precision to distinguish these scenarios, our synthetic experiments show that compositionally distinct atmosphere–haze scenarios become distinguishable at observational uncertainties below approximately 24 ppm when a wavelength-independent offset is allowed, and 31 ppm when it is not. Thus, with sufficiently precise observations and chemically consistent atmosphere-haze models, haze optical properties can provide diagnostic constraints on terrestrial exoplanet atmospheric composition.

## Introduction

Terrestrial exoplanets are key targets for assessing habitability and searching for life beyond the Solar System, yet their atmospheres remain the hardest to observe and interpret spectroscopically. As JWST and complementary facilities begin to probe terrestrial-size planets around nearby stars, transit spectra often appear muted or nearly featureless. Because most targets have so far been observed with only a small number of transits, these largely flat JWST transmission spectra allow radically different atmospheric states to fit the same data—from airless bodies to high-mean-molecular-weight secondary atmospheres or atmospheres whose molecular bands are suppressed by clouds/hazes (e.g., Lim et al. 2023; May et al. 2023; Zieba et al. 2023; Bennett et al. 2025). Unlike hydrogen-dominated giant planets, terrestrial planets are expected to host various secondary atmospheres shaped by outgassing, surface-atmosphere exchange, impacts and atmospheric escape, leading to a wide range of plausible compositions that cannot be reliably predicted a priori (e.g., Kite & Barnett 2020; Krissansen-Totton et al. 2024; Kreidberg & Stevenson 2025).

Diverse photochemical hazes are expected to form in these atmospheres based on our understanding of planetary atmospheric chemistry and observations of different types of exoplanets (e.g., Kreidberg et al. 2014; Sing et al. 2016; Hörst et al. 2018; Gao et al. 2020; Roy et al. 2025). Such hazes have distinct optical properties, further complicating the interpretation of the spectra of terrestrial exoplanets because the different hazes can influence opacity, scattering slopes, and absorption features, potentially mimicking or masking gaseous absorption (e.g., Brassé et al. 2015; Morley et al. 2015; Corrales et al. 2023; Drant et al. 2024; He et al. 2024; Li et al. 2025; Ohno et al. 2025). This is especially important for secondary atmospheres, where the mean molecular weight is often unknown. Weak transmission features can already reflect either a small atmospheric scale height or low molecular abundances; high-altitude haze opacity adds an additional ambiguity by raising the apparent continuum and muting molecular bands. On the other hand, hazes formed in different atmospheres may carry observable spectral signatures that can be used to classify the plausible atmospheric “regime” before attempting detailed composition characterization. The determination of such haze properties relies on laboratory experiments and atmospheric simulations, which provide essential physical constraints and have yielded valuable insights into haze formation and radiative effects across a range of planetary environments, including hydrogen-dominated giant planets, sub-Neptunes, and Titan-like atmospheres (e.g., Khare et al. 1984; Trainer et al. 2006; Arney et al. 2016; Gavilan et al. 2018; Hörst et al. 2018; Fleury et al. 2019; He et al. 2020a). However, few experimental studies systematically explore the diversity of haze formation pathways and optical properties across secondary atmospheres relevant to terrestrial exoplanets, limiting our ability to assess how hazes reshape observed spectra of such atmospheres.

In our companion laboratory study (Wang et al. 2026), we therefore simulated $H_2O$-, $N_2$-, and $CO_2$-dominated atmospheres in the lab to investigate the influence of CO versus $CH_4$ on haze formation (see Fig. 1 for experimental conditions). The gas mixtures considered here are not intended as retrieved compositions for any specific target, because current terrestrial-exoplanet transmission spectra cannot uniquely determine bulk atmospheric compositions. Instead, they are representative secondary-atmosphere end-members chosen to test how different dominant background gases affect haze formation and optical properties. Our companion work (Wang et al. 2026) demonstrated that redox state is a first-order control on haze yield and chemical complexity, with $CH_4$-bearing cases producing abundant, chemically diverse solid hazes whereas CO analogues yield little recoverable material. High haze yields imply larger haze optical depths and therefore a strong potential to suppress or reshape molecular features in the spectra, motivating direct laboratory measurements of haze optical properties and investigation of their observational impact.

Here, we build directly on the results of our companion work (Wang et al. 2026) and focus on the two experiments with the highest haze production rates, the $N_2$- and $H_2O$-dominated cases each containing 5% $CH_4$. The high haze yields (1.44 mg $h^{-1}$ for $N_2$-dominated and 1.49 mg $h^{-1}$ for $H_2O$-dominated) in these experiments enable quantitative transmittance measurements and the derivation of wavelength-dependent optical constants—specifically, the complex refractive indices $\boldsymbol{n(\lambda)}$ and $\boldsymbol{k(\lambda)}$—from optical through mid-infrared wavelengths (0.4-28.6 μm). We then incorporate these laboratory-derived optical constants, combined with previously published haze datasets, into the forward models PICASO (v3.2.2; Batalha et al. 2019; Mukherjee et al. 2023), a radiative transfer code for exoplanet spectra, and Virga (v0.3.2; Batalha et al. 2020), a cloud parameterization model, to simulate transit spectra across a range of terrestrial atmospheric scenarios. By comparing the resulting spectra, we assess the optical impact of hazes produced in diverse atmospheric compositions. To evaluate the implications for real observations, we first apply this haze-informed framework to the JWST/NIRSpec transmission spectrum of TRAPPIST-1e (Espinoza et al. 2025). Although stellar contamination and the lack of known atmospheric ground truth prevent a unique interpretation, this case provides a realistic testbed for assessing how composition-dependent haze optical properties influence atmospheric inference. Finally, we conduct controlled synthetic experiments using a reference spectrum with known haze-atmosphere properties to quantify how observational precision and baseline treatment govern the distinguishability of different haze–atmosphere scenarios.

# Methods

## Haze preparation and measurements

Motivated by the diversity of secondary atmospheres shaped by outgassing and atmospheric evolution (e.g., Moses et al. 2013; Gaillard & Scaillet 2014; Wogan et al. 2020), we produced the haze samples using the Planetary Haze Research (PHAZER) chamber (He et al. 2024; Wang et al. 2026). The haze-production experiments considered here included $N_2$-dominated, $H_2O$-dominated, and $CO_2$-dominated gas mixtures, with their initial compositions summarized in Fig. 1. For the optical measurements, we selected the haze products from the $CH_4$-bearing $H_2O$-dominated (75% $H_2O$/10% $N_2$/10% $CO_2$/5% $CH_4$) and $N_2$-dominated (75% $N_2$/10% $H_2O$/10% $CO_2$/5% $CH_4$) experiments. The gas mixtures were exposed to an AC glow discharge with an energy flux of approximately 170 W $m^{-2}$ at 300 K and 3.5 mbar for 100 h. Solid products were collected under inert conditions as powders scraped from chamber walls, and films directly deposited on prepositioned $CaF_2$ substrates. For the powder products, we measured the bulk density using a high-precision analytical balance and a helium gas pycnometer. The measured densities were 1.51 and 1.50 g $cm^{-3}$ for the $H_2O$-dominated and $N_2$-dominated samples, respectively. The detailed experimental and measurement procedure was described previously (He et al. 2024; Li et al. 2025).

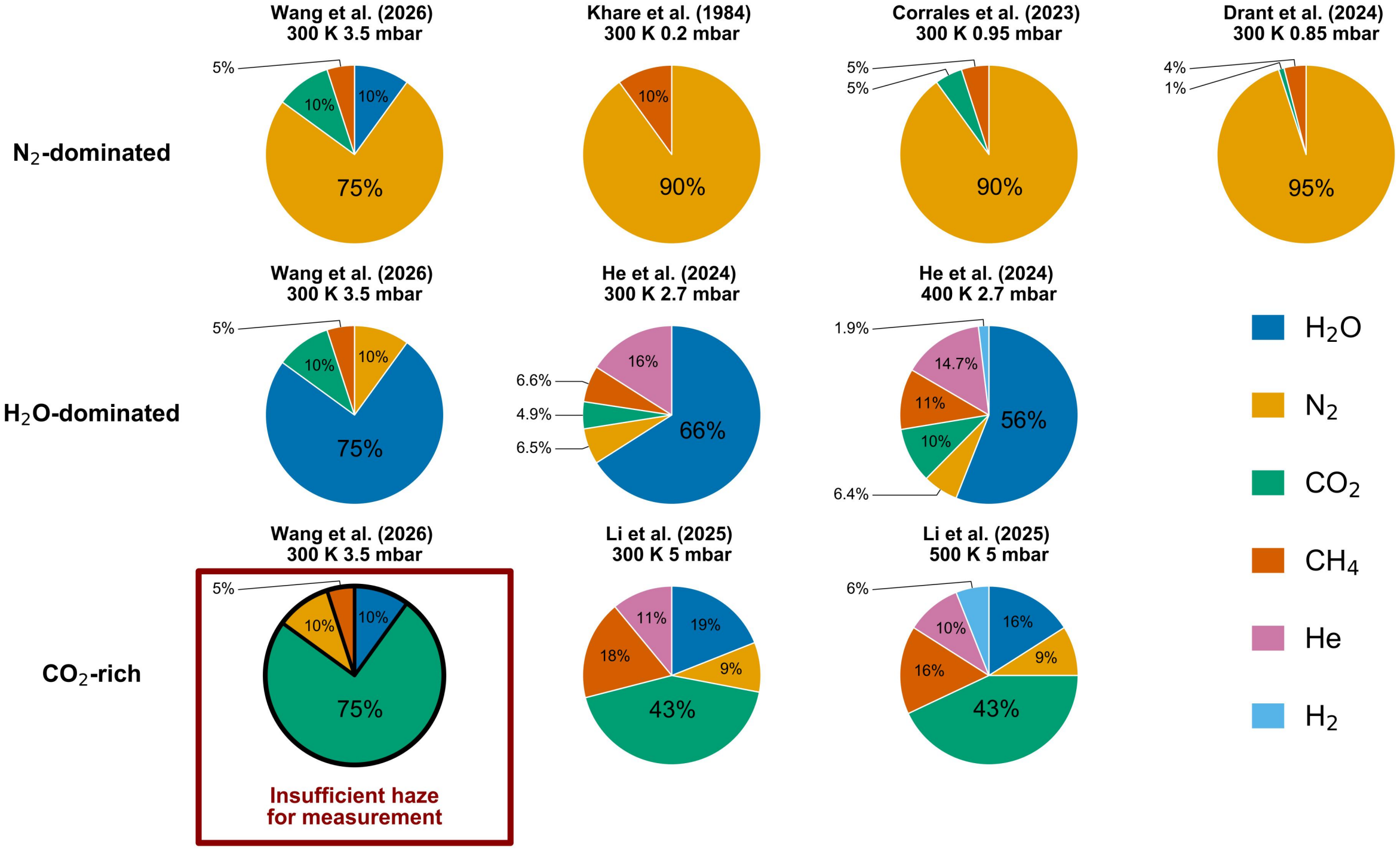

**Fig. 1. Initial gas compositions of the laboratory haze datasets considered in this study.** Pie charts show the initial gas mixing ratios of the experimental datasets, grouped by their dominant atmospheric constituents: $N_2$-dominated (top row), $H_2O$-dominated (middle row), and $CO_2$-rich (bottom row) atmospheres. Each panel identifies the corresponding study, experimental temperature, and pressure. Colors represent the relative abundances of $H_2O$, $N_2$, $CO_2$, $CH_4$, He, and $H_2$ in the initial gas mixtures. The Wang et al. (2026) $CO_2$-dominated experiment is included to illustrate the experimental composition, although insufficient haze material was recovered for optical-constant measurements.

For transmittance measurements, collected powders were prepared as KBr pellets, whereas haze films on $CaF_2$ substrates were measured directly. KBr powder was dried overnight at 110 °C and immediately transferred into the glovebox. Both KBr and haze powders were ground to fine particles (0.7-2.2 μm, examined using a Leica DM2700P microscope) using a ball-mill grinder and then mixed by two-step dilution to a haze mass fraction of 0.3%. The well-mixed haze/KBr mixture (209.8 and 180.0 mg for the $H_2O$- and $N_2$-dominated cases, respectively) was then loaded into a 13 mm die and pressed using a staged-force protocol, yielding pellets with a typical thickness of approximately 0.5 mm.

We measured the haze transmittance spectra using a vacuum Fourier-transform infrared (FTIR) spectrometer (Vertex 70V, Bruker Optics), following the general measurement procedures described by He et al. (2024). Measurements were performed at 294 K under vacuum (below 0.2 mbar), covering 0.4-28.6 μm with three overlapping detector/beamsplitter configurations: silicon diode/quartz (0.4–1.11 μm), DLaTGS/quartz (0.83–2.86 μm), and DLaTGS/KBr (1.25–28.6 μm). Haze/KBr pellets were measured relative to a pure KBr reference pellet, whereas haze films were measured relative to a blank $CaF_2$ substrate. We acquired 500 scans at an effective resolution of approximately 2 $cm^{-1}$. Interference fringes in the film spectra, primarily between 0.6 and 3 μm, were removed using polynomial-based de-fringing and smoothing before optical-constant derivation (Fig. 2).

The variable angle reflectance (VAR) of haze films was measured using a Seagull Variable Angle Reflection accessory equipped on the vacuum FTIR platform. Measurements were conducted under vacuum (below 0.2 mbar) at room temperature over 0.4–1.1 μm, at incidence angles of 15°, 30°, 45°, and 60°, using an aluminum mirror as the reflectance reference. Film thicknesses and refractive-index anchors were determined from the angle-dependent interference fringes using standard thin-film relations (He et al. 2024). The resulting thicknesses were 1.21 and 1.51 μm for the $H_2O$- and $N_2$-dominated samples, respectively.

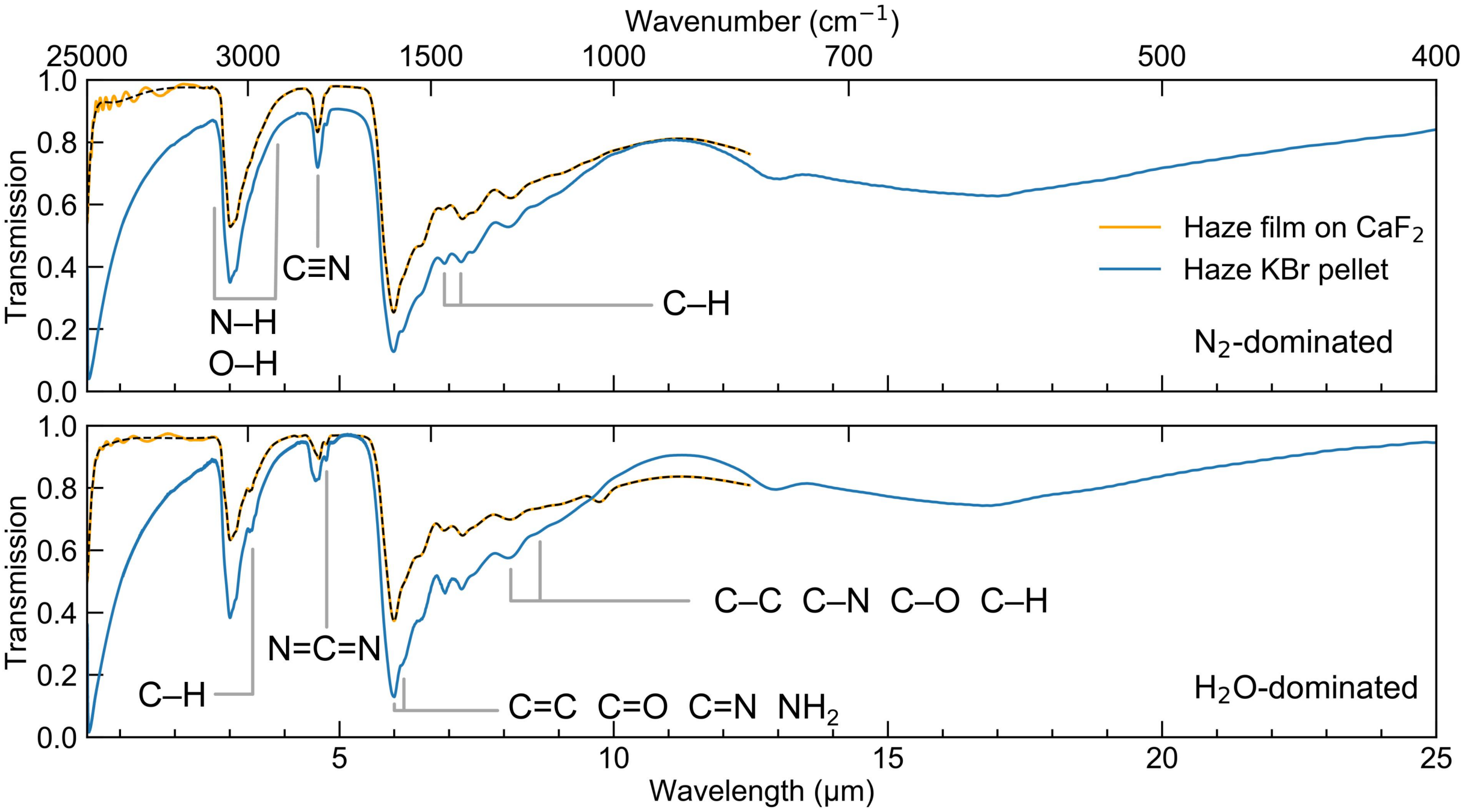

**Fig. 2. Transmittance spectra of the haze samples measured as films on $CaF_2$ (orange) and haze/KBr pellets (blue) from the $N_2$-dominated and $H_2O$-dominated experiments.** The film spectra exhibit interference fringes in the shorter wavelengths, which are removed to compare band shapes (black dashed curves). Gray labels mark absorptions of various functional groups (O–H, N–H, C≡N, C–H, C=N, C=C, C=O, $NH_2$, C–C, C–N, and C–O). Wavenumber is shown on the top axis, and wavelength is shown on the bottom axis. Over 2-9 μm, the pellets show stronger absorptions than the films, consistent with their larger effective haze thicknesses (2.71 μm pellet vs 1.51 μm film for the $N_2$-dominated case, and 3.14 μm pellet vs 1.21 μm film for the $H_2O$-dominated case). At shorter wavelengths (0.4-2.5 μm), the pellet spectra decline more steeply toward the optical than the films, consistent with enhanced scattering by particles embedded in the pressed matrix; we treat the film measurements as the more reliable constraint in this range. Beyond ~9 μm, $CaF_2$ absorption increasingly depresses film transmittance, reducing the utility of the film measurements at longer wavelengths.

## Derivation of the haze optical constants

Using the measured spectrum, we derived the optical constants of the haze analogues, or the complex refractive index $\boldsymbol{N=n+ik}$, where $\boldsymbol{n}$ is the real refractive index and $\boldsymbol{k}$ is the imaginary part. The imaginary refractive index $\boldsymbol{k}$ was determined from measured transmittance using the Beer-Lambert relation and effective sample thickness. For KBr pellets, the effective haze thickness $d$ was calculated from the haze mass $m$, pellet radius $r$ = 6.5 mm, and measured density $\rho$：

$$\boldsymbol{d = \frac{m}{\pi r^2 \rho}}, \quad \mathbf{(1)}$$

The effective pellet thicknesses were 3.14 and 2.71 μm for the $H_2O$- and $N_2$-dominated samples, respectively. Film thicknesses were obtained from VAR measurements as described above. The imaginary refractive index was calculated from the measured transmittance using the Beer-Lambert relation:

$$\boldsymbol{k(v) = \frac{\alpha(v)}{4\pi v} = -\frac{1}{4\pi v d}\ln\frac{I}{I_0}, \quad (2)}$$

We computed pellet-based $\boldsymbol{k(v)}$ using the measured transmittance of the haze/KBr pellet and the corresponding effective thickness calculated above. Here, $v$ is the wavenumber ($cm^{-1}$), $\alpha(v)$ is the absorption coefficient ($cm^{-1}$), and $d$ is the effective optical thickness (cm). $I$ and $I_0$ are the measured intensities through the sample and its corresponding reference, respectively, with transmittance $T(v) = I/I_0$. For pellets, $d$ is calculated using Equation (1), whereas for films it is the VAR-derived thickness.

The two sample geometries have different wavelength-dependent limitations: residual scattering by haze particles embedded in KBr can distort the pellet baseline at short wavelengths, whereas $CaF_2$ substrate absorption reduces the reliability of film transmittance at longer wavelengths, particularly beyond approximately 9 μm. We therefore combined film-derived $\boldsymbol{k}$ at shorter wavelengths with pellet-derived $\boldsymbol{k}$ at longer wavelengths, choosing the intersections of the independently derived curves as splice points (2.857 μm for the $H_2O$-dominated sample and 2.959 μm for the $N_2$-dominated sample), in order to avoids introducing additional artificial vertical shifts or rescaling. The wavelength-dependent uncertainties in $\boldsymbol{k}$ were estimated by propagating uncertainties in transmittance and effective optical thickness, including those associated with haze mass, measured density, and film thickness.

We calculated the real refractive index $\boldsymbol{n}$ from the combined $\boldsymbol{k}$ spectrum using the subtractive Kramers–Kronig (SKK) method using the following relationship:

$$\boldsymbol{n(v) = n_0 + \frac{2(v^2 - v_0^2)}{\pi} P \int_0^\infty \frac{v'k(v')}{(v'^2 - v^2)(v'^2 - v_0^2)} \mathrm{d}v', \quad (3)}$$

where $n_0$ is the VAR-derived anchor values and $P$ denotes the Cauchy principal value. The measured range (350–25,000 $cm^{-1}$) was integrated numerically, and $\boldsymbol{k} = 0.08$ was assumed outside this range following Khare et al. (1984). To assess anchor sensitivity, we repeated the SKK calculation for 61 reference wavenumbers between 11,000 and 17,000 $cm^{-1}$, in steps of 100 $cm^{-1}$, using the corresponding VAR-derived anchor values. We adopted the median of the 61 resulting $\boldsymbol{n}$ spectra as the nominal solution and report 14,000 $cm^{-1}$ as the representative anchor. The wavelength-dependent $1\sigma$ spread among these anchor-dependent solutions was used as the uncertainty envelope for $\boldsymbol{n}$.

## Radiative-transfer modeling

To quantify observable effects of these hazes, we translate the laboratory haze optical constants into observable impacts using a forward-modeling framework. We compute haze scattering and absorption properties using Mie theory, assuming spherical particles, with the PyMieScatt package (Sumlin et al. 2018) implemented in the Virga aerosol code (v0.3.2; Batalha et al. 2020). These properties are then incorporated into the PICASO radiative-transfer code (v3.2.2; Batalha et al. 2019; Mukherjee et al. 2023) to generate synthetic transit spectra, enabling a controlled assessment of how haze optical constants modulate the spectra of terrestrial-relevant atmospheres. We perform parallel simulations with the optical constants of haze samples from our $H_2O$- and $N_2$-dominated experiments alongside prior laboratory datasets, and we include the dataset of Li et al. (2025) (300 K) to extend the comparison to $CO_2$-rich atmospheres. To keep the atmospheric background consistent with the laboratory haze-forming conditions, we pair each haze optical-constant dataset with a composition-matched atmospheric scenario. We considered three composition-matched hazy atmospheric scenarios — $H_2O$-dominated, $N_2$-dominated, and $CO_2$-rich — using TRAPPIST-1e as a template to set the absolute transit-depth scale (Fig. 4). Stellar and planetary parameters ($R_{star}$, $M_{planet}$, $R_{planet}$) are adopted from Agol et al. (2021) and Piaulet-Ghorayeb et al. (2025). We adopted an isothermal temperature profile of 300 K and a 100-layer pressure grid spanning 1 bar to $1 \times 10^{-10}$ bar. Gas opacities for $CO_2$ (Huang et al. 2014), $CH_4$ (Yurchenko et al. 2013; Yurchenko & Tennyson 2014; Hargreaves et al. 2020), $H_2O$ (Polyansky et al. 2018), $N_2$ (Rothman et al. 2013), and He (Saumon et al. 2012) were taken from the PICASO opacity framework, and spectra were computed at high internal spectral resolution (R = 15000) before being binned to the relevant observational grid for comparison. All models assume an isothermal pressure-temperature profile of 300 K from 1 to $10^{-10}$ bar with an upper-atmospheric haze layer at $10^{-4}$-$10^{-6}$ bar, consistent with expected photochemical haze formation in planetary atmospheres and with the laboratory conditions explored here (Moses 2014; Tsai et al. 2023; Wang et al. 2026). We follow a representative haze particle size (40 nm) from previous laboratory studies (He et al. 2018; He et al. 2020a; He et al. 2020b; Wang et al. 2026) and adopt a haze column density of $3.0 \times 10^{12}$ $cm^{-2}$, representative of a moderately hazy atmosphere (Lavvas et al. 2010). The total haze column density was distributed evenly among the model layers within the prescribed haze-layer boundaries. To compare the impact of different haze optical constants, we fixed the gas composition, haze layer boundaries, haze column density, and particle radius within each atmospheric scenario. For the comparison, we used the hazy spectra of our $H_2O$- and $N_2$-dominated cases and the $CO_2$-rich spectrum computed with the 300 K haze optical constants from Li et al. (2025). The gas compositions are consistent with our laboratory experiments, as shown in Fig. 1.

## TRAPPIST-1e observational comparison

To test if the laboratory-derived haze signatures can help distinguish hazy terrestrial atmospheric scenarios within current observations, we adopt TRAPPIST-1e as a template to translate laboratory-derived haze optical constants into observable transit spectra. This choice is motivated both by its status as a representative temperate terrestrial exoplanet and by its prominence as a key target for atmospheric characterization and habitability assessment. We use the visit-combined JWST/NIRSpec PRISM transmission spectrum of TRAPPIST-1e reported by Espinoza et al. (2025), which was derived from four transits over 0.6-5 μm after marginalizing over visit-dependent stellar contamination with a Gaussian-process model. Using this spectrum as an observational reference, we constructed three haze-informed forward-model grids corresponding to the $H_2O$-, $N_2$-dominated and $CO_2$-rich atmospheric regimes, using the same laboratory-matched haze optical constants and bulk atmospheric compositions as in the forward-model calculations described above. We did not introduce additional gases or modify the background chemistry, so that each model remained tied to the experimental regime from which its haze optical constants were derived. All models used the same pressure grid from 1 bar to $1 \times 10^{-10}$ bar, the same pressure-temperature profile and the same particle-size setting as in the forward-model comparison. We then explored a limited haze-parameter space for each scenario by varying the total haze column density from $1×10^{11}$ to $1×10^{13}$ $cm^{-2}$ and allowing the haze layer to occupy different vertical placements within the $10^{-2}$ to $10^{-6}$ bar region.

To quantify how well each haze-atmosphere model reproduces the observation while accounting for the uncertainty in each spectral bin, we used the reduced chi-square statistic:

$$\boldsymbol{\chi_{\nu}^{2} = \frac{1}{\nu}\sum_{i=1}^{N}\frac{(D_i^{model} + C - D_i^{obs})^2}{\sigma_i^2}}, \quad (4)$$

Here, $D_i^{model}$ and $D_i^{obs}$ are the modeled and observed transit depths in spectral bin i, respectively; $\sigma_i$ is the symmetrized $1\sigma$ observational uncertainty, calculated as the mean of the reported upper and lower uncertainties; $N$ is the number of spectral bins; $\nu$ is the number of degrees of freedom; and $C$ is a wavelength-independent transit-depth offset.

## Controlled synthetic experiment

For the controlled synthetic experiment, we used the same laboratory-matched bulk atmospheric compositions and constructed five haze-atmosphere grids. We first defined a known $H_2O$-dominated reference spectrum, with a particle radius of 40 nm, a column density of $9.53 × 10^{11}$ $cm^{-2}$ and a pressure range spanning two orders of magnitude, with a haze-top pressure at $10^{-5}$ bar. We then compared this reference spectrum against five cases ($H_2O$ gas + $H_2O$ haze, $H_2O$ gas + $N_2$ haze, $H_2O$ gas + $CO_2$ haze, $N_2$ gas + $N_2$ haze and $CO_2$ gas + $CO_2$ haze). In each case, we varied the total haze column density from $1 × 10^{8}$ to $1 × 10^{13}$ $cm^{-2}$, the particle radii from 10 to 310 nm and the haze-layer vertical placement between $10^{-3}$ and $10^{-6}$ bar, using a fixed haze-layer thickness of 2 orders of magnitude in pressure. This produced 46,500 spectra for each scenario. All spectra were degraded to a spectral resolution of R = 300 to approximate the resolution scale of JWST transmission spectroscopy.

We classified the $H_2O$ gas + $H_2O$ haze grid as the reference-matched gas – haze regime, the other two $H_2O$ gas grids as cases of fixed-atmosphere haze mismatch, and the $N_2$ and $CO_2$ gas grids as alternative composition-matched regimes. Before introducing observational noise, we first quantified the intrinsic spectral differences between each candidate model and the reference spectrum using the root-mean-square (RMS) residual:

$$\mathrm{RMS} = \sqrt{\frac{1}{N}\sum_{i=1}^{N}(D_i^{model} + C - D_i^{ref})^2}, \quad (5)$$

where $D_i^{model}$ and $D_i^{ref}$ are the modeled and reference transit depths at each wavelength bin, respectively, and N is the number of spectral points. We fitted a wavelength-independent offset $C$ to each candidate spectrum in order to account for uncertainty in the absolute transit-depth baseline and isolate differences in spectral shape. For each of the five model grids, candidate spectra were ranked by their RMS residuals, and the lowest 1% (465 out of 46,500 models) were selected to characterize the intrinsic spectral differences among the haze-atmosphere scenarios. We then calculated the RMS residual between the median of the selected, offset-adjusted spectra and the reference spectrum .

To simulate observations at different precision levels, we added independent Gaussian noise to the reference transit spectrum (R=300). We considered Gaussian uncertainties ranging from 0.5 to 50 ppm in steps of 0.5 ppm, yielding 100 uncertainty levels in total. For each uncertainty level, we generated 50 independent noise realizations using different random seeds. For each realization, all candidate spectra in the five grids were evaluated against the noisy reference spectrum using a $\boldsymbol{\chi^2}$ goodness-of-fit test, assuming independent Gaussian errors (Livadiotis 2014). We set the significance level to $\alpha = 0.05$ (Cowles & Davis 1982), corresponding to a critical reduced $\boldsymbol{\chi^2}$ of 1.0688 for the spectral sampling used here ($\nu = 1174$). At each uncertainty level, we counted the number of model spectra meeting this reduced $\boldsymbol{\chi^2}$ criterion in each grid for each realization, separately for cases with and without a fitted offset, to assess how observational precision and baseline constraints affect our ability to exclude alternative gas-haze regimes.

# Results

## Haze optical constants derived from transmittance measurements

We measured transmittance spectra of haze samples produced in the $H_2O$- and $N_2$-dominated experiments conducted in the PHAZER chamber using an AC glow discharge, as reported by Wang et al. (2026), using thin films deposited on $CaF_2$ substrates and KBr pellets prepared from the collected haze powders. The measured spectra exhibit major infrared absorption structures broadly consistent with mixed O- and N-bearing organic functional groups summarized in He et al. (2024), with the corresponding transmittance spectra shown in Figure 2. As discussed in our companion study, haze samples produced from both $H_2O$- and $N_2$-dominated cases contain broadly similar classes of organic functional groups with different relative abundances, implying composition-dependent intrinsic optical properties. However, we cannot discriminate such differences between samples based solely on the transmittance spectra of the samples due to the different film/pellet thicknesses. Therefore, we derive wavelength-dependent optical constants to quantify their intrinsic properties following the same general framework described by He et al. (2024). We derived the imaginary refractive index $\boldsymbol{k(\lambda)}$ from thickness-corrected transmittance, combining film-derived values at shorter wavelengths with pellet-derived values beyond approximately 3 μm. The real refractive index $\boldsymbol{n(\lambda)}$ was obtained through a subtractive Kramers-Kronig relation anchored by variable-angle reflectance measurements. Fig. 3 summarizes the wavelength-dependent optical constants derived for the haze samples produced in the $N_2$- and $H_2O$-dominated experiments and compares them with published laboratory datasets to assess similarities and differences across terrestrial-relevant compositional regimes. The initial gas compositions and experimental conditions for these experiments are shown in Fig. 1. The two samples characterized here form a controlled pair: both were produced at 300 K and 3.5 mbar with the same $CH_4$ abundance and the same minor-gas inventory. To place these new measurements in the context of existing laboratory haze optical constants, we selected prior datasets with broadly related bulk gas chemistry as compositional reference points. The $N_2$-dominated benchmarks from Khare et al. (1984), Corrales et al. (2023), and Drant et al. (2024) likewise differ from our $N_2$-dominated experiment in $CH_4$ and $CO_2$ abundance, pressure, temperature, experimental setup, and/or optical constant determination strategy. The closest $H_2O$-dominated comparisons are from He et al. (2024), but those experiments were guided by high-metallicity equilibrium-chemistry calculations and differ in gas compositions, pressure, and, for the 400 K sample, temperature. Because the $CO_2$-dominated experiments in Wang et al. (2026) did not yield sufficient material for optical-constant derivation, Li et al. (2025) is included as the only available $CO_2$-rich optical-constant benchmark.

The optical constants retrieved for the haze sample from the $H_2O$-dominated experiment **(cyan)** closely match the spectral profile reported by He et al. (2024) across the measured wavelength range **(Fig. 3c, 3d)**, indicating a common set of dominant absorbing functional groups despite differences in absolute amplitude. Specifically, our $\boldsymbol{k}$ values are systematically higher across most characteristic bands, while $\boldsymbol{n}$ values are correspondingly lower over the same spectral region. The offsets of absolute magnitudes among datasets reflect differences in simulated atmospheric conditions, such as gas composition, reaction temperature, measurement instruments or methods. Similarly, the $N_2$-dominated case here **(red)** shows broadly consistent infrared band positions and functional group signatures compared to previous datasets (Khare et al. 1984; Corrales et al. 2023; Drant et al. 2024) **(Fig. 3a, 3b)**. Quantitatively, the $\boldsymbol{k}$ values derived here fall between the values reported by Corrales et al. (2023) (C/O = 1.0) and Drant et al. (2024) (4% $CH_4$), indicating our haze sample exhibits intermediate absorption levels among hazes formed in $N_2$-dominated atmospheres while preserving similar spectral patterns. A comparable ordering is observed for the $\boldsymbol{n}$ values, with Corrales et al. (2023) reporting the highest $\boldsymbol{n}$ levels, followed by this work, and slightly lower values in Khare et al. (1984) and Drant et al. (2024). Alignment of the peak positions across independent experiments indicates that $N_2$-dominated atmospheric environments tend to produce hazes with similar underlying organic structures and corresponding optical signatures. However, these systematic offsets in magnitude could produce substantial changes in spectral slopes, haze extinction, and planetary albedo. The pressure and gas composition among different experiments may influence haze formation and the resulting optical properties. However, the available experimental datasets do not yet allow us to resolve the impact of pressure or gas composition on haze optical constants, because other experimental conditions such as temperature, energy source, experimental apparatus, and optical measurement methods can all contribute to the observed difference. Future systematic laboratory investigations that independently constrain experimental conditions, including temperature, pressure, and gas composition using a consistent experimental and measurement setup, are needed to establish quantitative relationships between haze formation conditions and their resulting optical properties.

Taken together, the cross-laboratory comparisons in Fig. 3 demonstrate that, within a given atmospheric compositional class, haze optical constants share broadly similar spectral signatures and dispersion trends. For both $H_2O$- and $N_2$-dominated conditions, cross-laboratory differences are largely reflected in the absolute magnitudes of $\boldsymbol{k}$ and $\boldsymbol{n}$, rather than changes in characteristic spectral features. However, even modest differences in the detailed shapes of the optical-constant curves—such as slopes, shoulders, and fine-scale spectral features—can be amplified through radiative-transfer effects by altering extinction, single-scattering albedo, and phase function. As a result, optical constants that appear broadly similar at first glance may produce substantially different observable spectra. These considerations highlight the need to evaluate how apparently modest differences in haze optical constants propagate into observable signatures, thereby bridging laboratory measurements and the interpretation of transit spectra for terrestrial exoplanets.

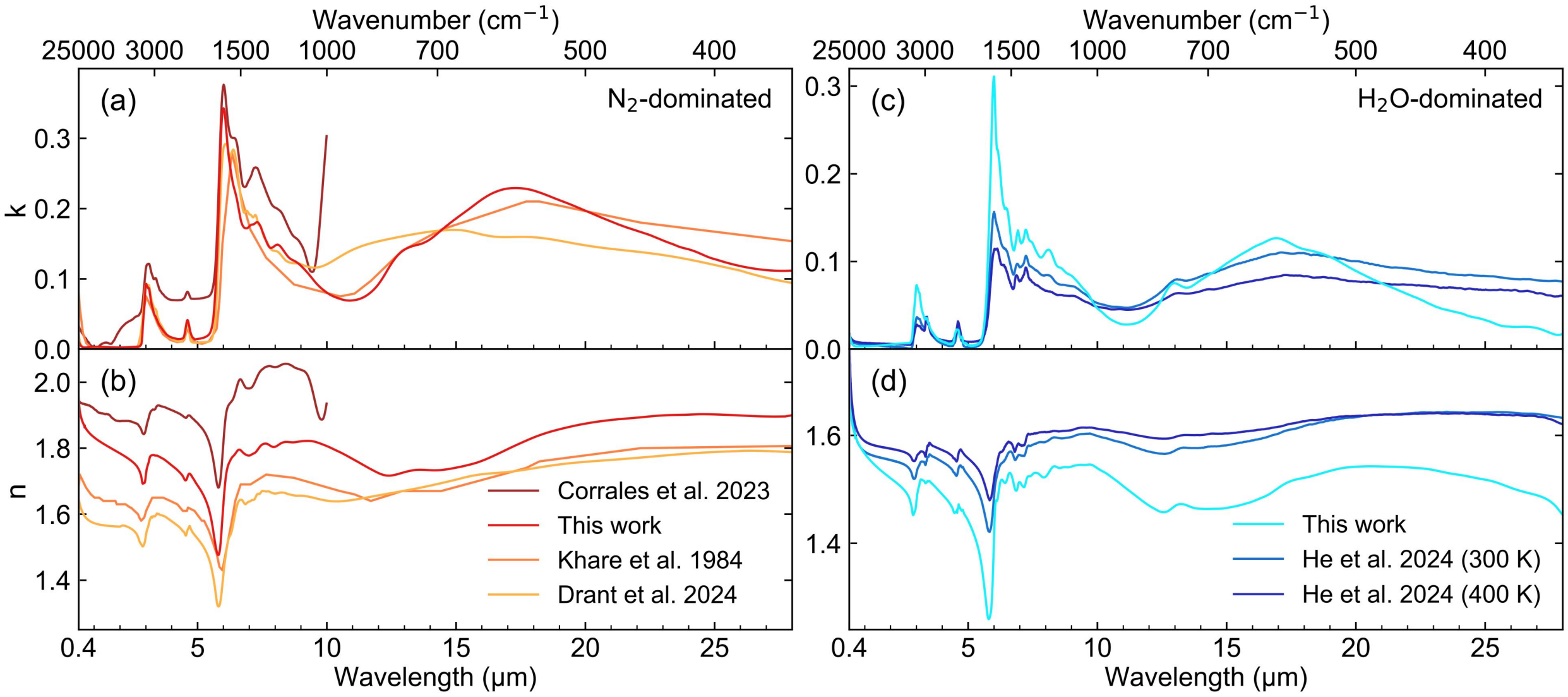

**Fig. 3. The optical constants for the haze samples produced under $H_2O$- and $N_2$-dominated conditions.** Imaginary parts (top panels) and real parts (bottom panels) of the complex refractive index derived for the haze samples from our $N_2$-dominated experiments (a, b) and $H_2O$-dominated (c, d) compared to published laboratory datasets. For the $H_2O$-dominated case, our results are shown alongside optical constants for two haze samples (300 and 400 K) reported by He et al. (2024). For the $N_2$-dominated case, we compared our results with those from Khare et al. (1984), Corrales et al. (2023), and Drant et al. (2024). Across studies, the optical constants show broadly consistent feature positions, with differences primarily in their absolute magnitudes which highlight the need for systematic study of haze optical constants using a consistent experimental and measurement setup. Wavenumber is shown on the top axis, and wavelength is shown on the bottom axis. The uncertainties in the derived optical constants are not shown for clarity, because they are generally small relative to the plotted line widths. The data used to create this figure are available in the online article.

## Comparison of haze impacts on synthetic transit spectra

Fig. 4 compares synthetic transit spectra for three different atmospheric scenarios simulated using haze optical constants from multiple laboratory settings. For each atmospheric case (Fig. 4a-c), the spectra are simulated with the same parameters except the haze optical constants to isolate the effect of hazes. The resulting spectra show that different hazes reshape the gas features to varying levels but yield broadly consistent spectra within each atmospheric regime. For the $H_2O$-dominated atmosphere, spectra computed using the optical constants derived in this work closely resemble those in He et al. (2024), while our haze produces a stronger feature around 3 μm and a double-peak structure around 4.5-4.8 μm. For the $N_2$-dominated atmosphere, the spectrum computed using the optical constants of Corrales et al. (2023) stands out clearly from the other datasets, producing much stronger haze extinction that substantially suppresses molecular absorption and yields a muted, nearly flat transit spectrum. In contrast, spectra based on the optical constants of Khare et al. (1984), Drant et al. (2024), and this work exhibit broadly similar haze effects, in which gas features are only moderately attenuated and remain discernible. For the $CO_2$-rich atmosphere, spectra computed from the Li et al. (2025) datasets largely overlap except near ~4.7 μm, where the 500 K case shows an additional pronounced absorption feature. Across all three atmospheric compositions, several haze features recur near ~3 μm and ~5.9 μm, while the strongest separation occurs between 4.5-4.6 μm.

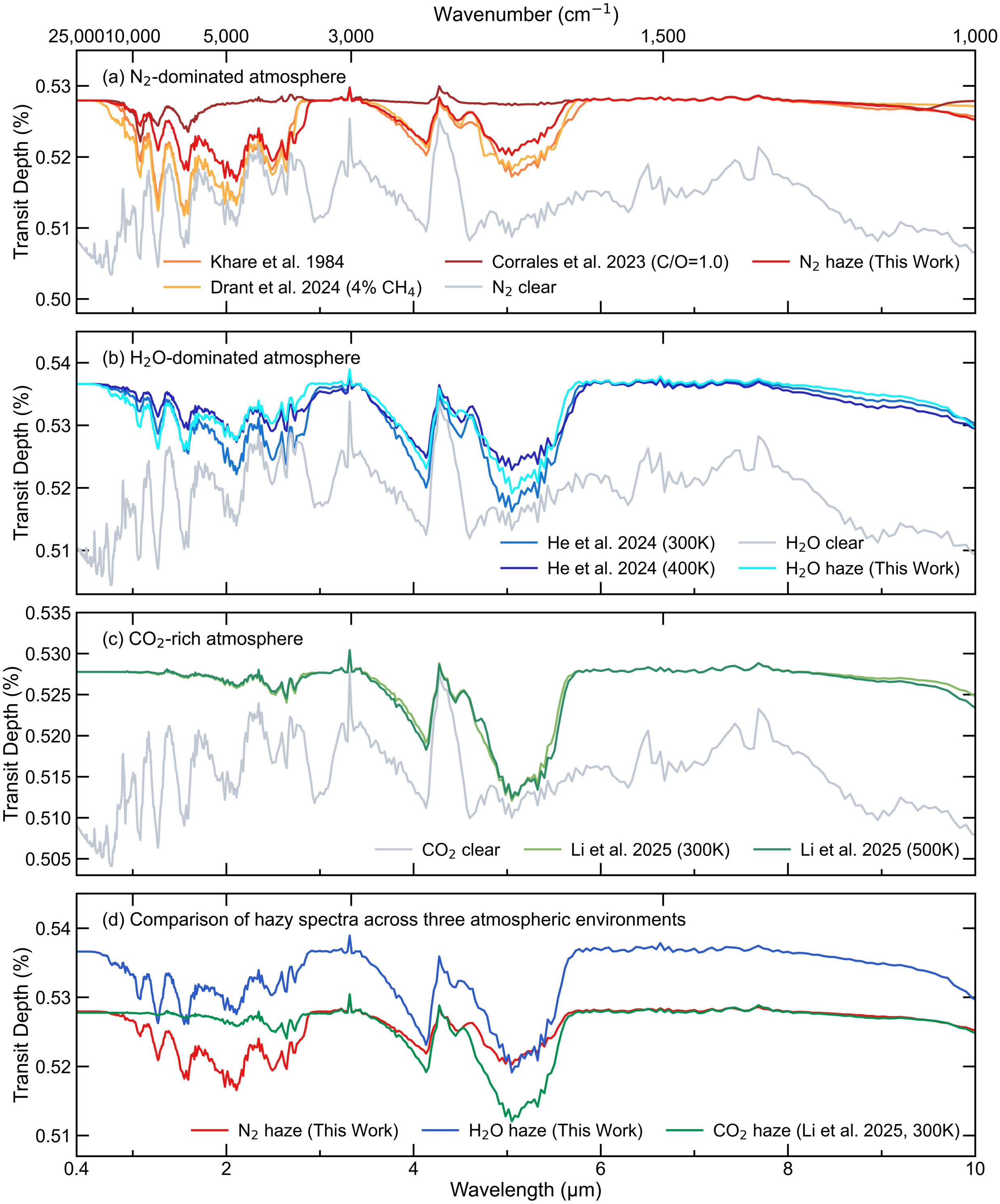

**Fig. 4. Modeled transit spectra for three atmospheric scenarios using laboratory haze optical constants.** All models use a pressure grid from 1 to $10^{-10}$ bar, with haze confined to $10^{-4}$-$10^{-6}$ bar, adopting a total haze column density Ndz = $3×10^{12}$ $cm^{-2}$ and particle radii of 40 nm. The hazy spectra generated by PICASO simulate an $N_2$-dominated atmosphere (a), an $H_2O$-dominated atmosphere (b), and a $CO_2$-rich atmosphere (c), shown relative to the corresponding clear cases. The spectra are computed with different laboratory haze optical-constant datasets within each atmospheric setting: (a) this work versus Khare et al. (1984), Corrales et al. (2023), and Drant et al. (2024), (b) this work versus He et al. (2024), and (c) Li et al. (2025). The gas compositions for the three atmospheric scenarios are 75% $N_2$/10% $CO_2$/10% $H_2O$/5% $CH_4$ ($N_2$-dominated), 75% $H_2O$/10%

$CO_2$/10% $N_2$/5% $CH_4$ ($H_2O$-dominated), and 43% $CO_2$/19% $H_2O$/18% $CH_4$/11% He/9% $N_2$ ($CO_2$-rich). Panel (d) places the three hazy atmospheric regimes on a common scale, where each hazy model uses composition-matched gas and haze inputs (a-c).

To highlight both shared characteristics and composition-dependent differences, we place these three spectra in one panel for direct comparison (Fig. 4d). The higher transit depth for the $H_2O$-dominated atmosphere follows from its lower mean molecular weight (21.5 g/mol versus 28.0 and 28.2 g/mol for the $N_2$-dominated, i.e., 75% $N_2$ and $CO_2$-rich, i.e., 43% $CO_2$ cases) and correspondingly larger scale height. These amplitude differences are difficult to use as a standalone diagnostic across real targets, but with precise constraints on temperature, gravity, and stellar and planetary radii they can provide complementary evidence on atmospheric mean molecular weight. Separately, the $CO_2$-rich atmosphere shows stronger haze extinction at shorter wavelengths (0.6 to 3 μm) than the $H_2O$- and $N_2$-dominated cases under the same particle radius and haze column density. Conversely, reproducing the same short-wavelength suppression in a non-$CO_2$ bulk atmosphere would generally require substantially different haze loading or particle properties, underscoring that haze optical properties should be chosen consistently with their relevant background atmospheres (Corrales et al. 2023; He et al. 2024). Between 5 and 6 μm, the transit depth of both the $H_2O$- and $N_2$-dominated hazy spectra exceed those of the $CO_2$-rich case, but the $N_2$-dominated spectrum converges toward the $CO_2$-rich spectrum beyond ~5.7 μm while the $H_2O$-dominated spectrum maintains a higher transit depth at the longer wavelengths. The persistent elevation of the $H_2O$-dominated case is expected from its larger atmospheric scale height, which raises the overall spectral feature amplitude. By contrast, the $N_2$-dominated atmosphere has a similar scale height to that of the $CO_2$-rich case, while $N_2$-dominated haze leads to a higher extinction level near 5 μm, indicating a broad haze-driven spectral feature in this range. Last, a haze-driven feature at approximately 4.5-4.8 μm provides the most diagnostic separation among the three atmospheric cases. In the $H_2O$-dominated atmosphere, this feature appears as a double-peaked structure, with one broader component near 4.5-4.6 μm consistent with C≡N stretching and the other near 4.76 μm consistent with N=C=N stretching. By contrast, the $CO_2$-rich atmosphere shows only a single peak near 4.5-4.6 μm, consistent with C≡N stretching, whereas the $N_2$-dominated atmosphere shows a slightly red-shifted peak near 4.6-4.7 μm indicative of C≡N stretching. Such a difference is subtle but may be informative for distinguishing haze types. Resolving this structure would require higher observational precision and spectral resolving power than current space-based observatories are capable of in transmission geometry, motivating future observations with improved sensitivity and spectral resolution.

## Application to TRAPPIST-1e: current observational limit and interpretation degeneracy

Figure 5a shows that compositionally distinct atmosphere-haze scenarios—$H_2O$-dominated, $N_2$-dominated, and $CO_2$-rich cases—can converge to similarly muted spectral signatures and comparable reduced chi-squared value, highlighting substantial degeneracy in current data interpretations. These similar fits are obtained despite the different atmospheric backgrounds, haze optical constants and haze-parameter choices involved. The TRAPPIST-1e comparison therefore shows that the haze-sensitive structures identified above are not yet distinguishable in the present data: physically distinct haze-atmosphere scenarios can converge toward similar spectral shapes under current observational uncertainties.

The decomposition of each representative model (Fig. 5b-d) reveals that this convergence arises from different balances between gas absorption and haze extinction. Gas absorption varies with atmospheric composition, while haze reshapes the continuum and suppresses spectral features to yield superficially similar spectra. These models therefore imply not only different parameter values, but also different physical interpretations. A residual discrepancy near 4.0 μm persists across all three models, which may reflect uncertainties in stellar contamination correction and data reduction, or unaccounted opacity, potentially including sulfur-bearing species. Current data, however, are insufficient to identify its origin.

This degeneracy reflects the current state of TRAPPIST-1e observations rather than the absence of diagnostic information in the haze models. Recent JWST transit observations of TRAPPIST-1e are affected by substantial visit-to-visit variability and stellar contamination, which limits direct comparison between laboratory-informed forward models and observational data. Specifically, Espinoza et al. (2025) reported four JWST/NIRSpec PRISM transits with significant stellar contamination affecting the observed spectral structure, and Glidden et al. (2025) showed that these data provide no strong evidence either for or against a secondary atmosphere, with both bare-rock and high-mean-molecular-weight $N_2$-dominated atmospheric interpretations remaining viable. Ongoing efforts aim to correct for stellar contamination by conducting coordinated observations of TRAPPIST-1b and TRAPPIST-1e, using the former as a reference to better isolate and correct for stellar contamination effects (Allen et al. 2026). Photochemical modeling further shows that some molecular interpretations of the current TRAPPIST-1e spectrum may be difficult to sustain under plausible atmospheric chemical scenarios (Ranjan et al. 2025), while the number of currently available transits remains below earlier detectability estimates for characterizing high-mean-molecular-weight terrestrial atmospheres with aerosols (Lustig-Yaeger et al. 2019). Because the current observed spectrum lacks a known ground truth, it cannot determine the precision at which different haze-atmosphere scenarios should become distinguishable. We therefore turn to a controlled synthetic experiment, using a reference spectrum with known haze-atmosphere properties to determine how observational precision affects the separation between distinguishable and degenerate interpretations.

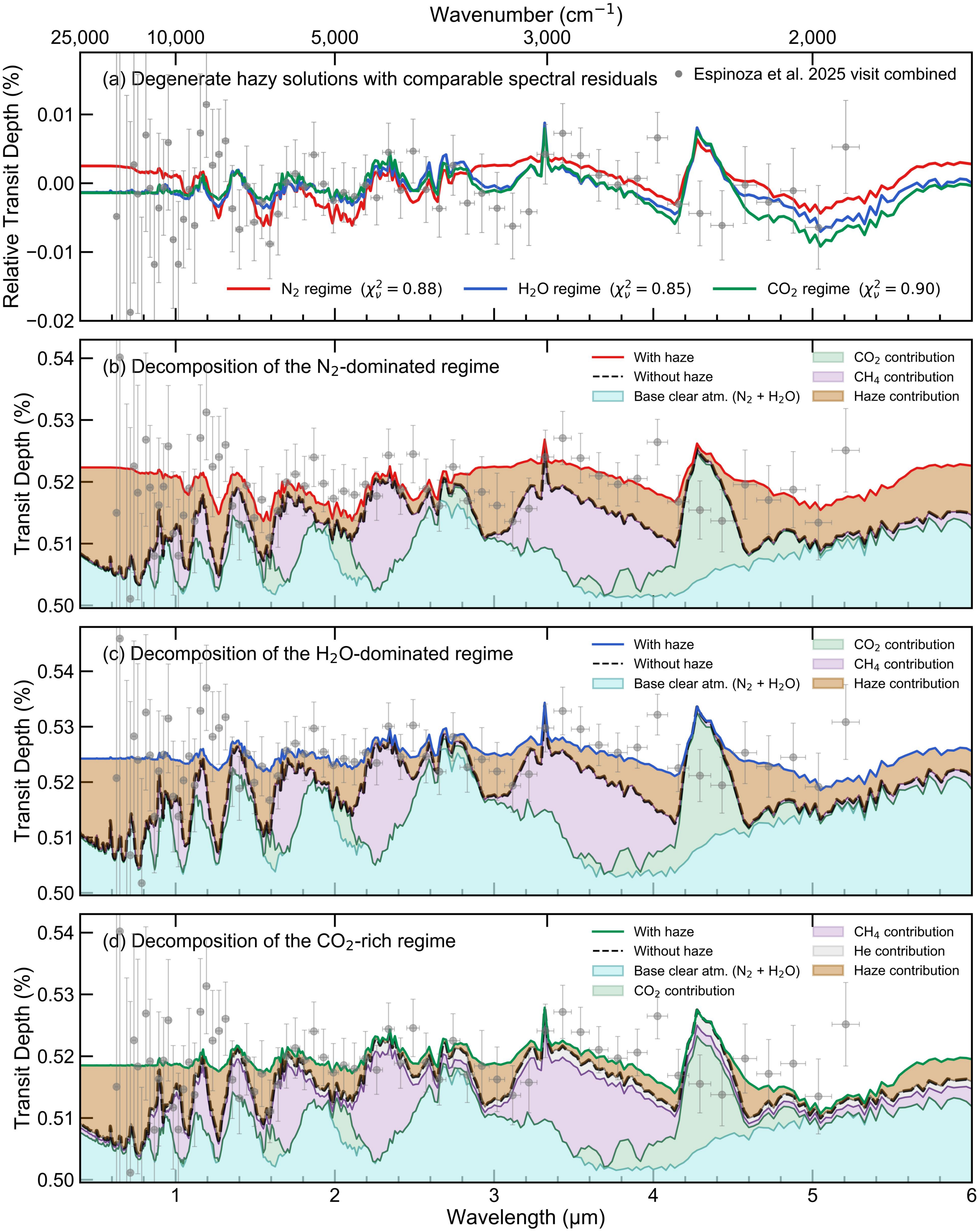

Wavenumber ($cm^{-1}$)
25,000 10,000 5,000 3,000 2,000
Relative Transit Depth (%)
0.01 0.00 −0.01 −0.02
(a) Degenerate hazy solutions with comparable spectral residuals
Espinoza et al. 2025 visit combined
$N_2$ regime ($\chi^2_\nu = 0.88$)
$H_2O$ regime ($\chi^2_\nu = 0.85$)
$CO_2$ regime ($\chi^2_\nu = 0.90$)
Transit Depth (%)
0.54 0.53 0.52 0.51 0.50
(b) Decomposition of the $N_2$-dominated regime
With haze
Without haze
Base clear atm. ($N_2 + H_2O$)
$CO_2$ contribution
$CH_4$ contribution
Haze contribution
Transit Depth (%)
0.54 0.53 0.52 0.51 0.50
(c) Decomposition of the $H_2O$-dominated regime
With haze
Without haze
Base clear atm. ($N_2 + H_2O$)
$CO_2$ contribution
$CH_4$ contribution
Haze contribution
Transit Depth (%)
0.54 0.53 0.52 0.51 0.50
(d) Decomposition of the $CO_2$-rich regime
With haze
Without haze
Base clear atm. ($N_2 + H_2O$)
$CO_2$ contribution
$CH_4$ contribution
He contribution
Haze contribution
1 2 3 4 5 6
Wavelength (μm)

**Fig. 5. Multiple haze-atmosphere scenarios reproduce the current TRAPPIST-1e transmission spectrum.** Gray points show the four-visit combined JWST/NIRSpec PRISM transmission spectrum of TRAPPIST-1e from Espinoza et al. (2025), plotted as relative transit depth with $1\sigma$ uncertainties. Colored curves show representative best-fitting forward models for $N_2$-, $H_2O$-dominated and $CO_2$-rich haze-atmosphere scenarios using composition-specific haze optical constants. The three models yield similar reduced $\chi^2$ of 0.88, 0.85, 0.90, respectively. The haze properties adopted in the three representative models differ substantially: under the same model parameters (planetary radius, P-T assumptions, and particle size), the $H_2O$-dominated model uses a larger haze column ($1.83 \times 10^{12}$ $cm^{-2}$) and a deeper haze layer ($P_{base} = 6.11 \times 10^{-3}$ bar, $P_{top} = 1 \times 10^{-4}$ bar), whereas the $N_2$-dominated and $CO_2$-rich models use lower haze columns ($6.16 \times 10^{11}$ and $4.28 \times 10^{11}$ $cm^{-2}$) and higher-altitude haze layers ($P_{base} = 1.93 \times 10^{-4}$ bar, with $P_{top} = 1.39 \times 10^{-5}$ bar and $1 \times 10^{-4}$ bar, respectively).

## Observational precision controls haze–atmosphere distinguishability

Using the known $H_2O$ gas + $H_2O$ haze spectrum as a reference, we first examine the intrinsic spectral differences among the five model grids and then assess how these differences affect model distinguishability under different observational precisions. Figure 6 shows the median spectra of the lowest-RMS 1% of models in each grid. Panel (a) isolates fixed-atmosphere haze mismatch under the same $H_2O$-dominated atmospheric background, whereas panel (b) compares the reference-matched gas-haze regime with alternative composition-matched regimes. Although all scenarios yield relatively small RMS residuals (RMS residual < 17 ppm), their residuals retain distinct spectral structures rather than appearing as random scatter. Deviations from the reference spectrum reach tens of ppm, with local residuals approaching ~45 ppm, especially around 1-2 μm and across the 4-5 μm band. These wavelength-dependent differences preserve haze-specific absorption features consistent with the spectral behavior in Fig. 4d, while their persistence across different atmospheric backgrounds indicates that they arise from the haze optical properties themselves rather than fitting noise.

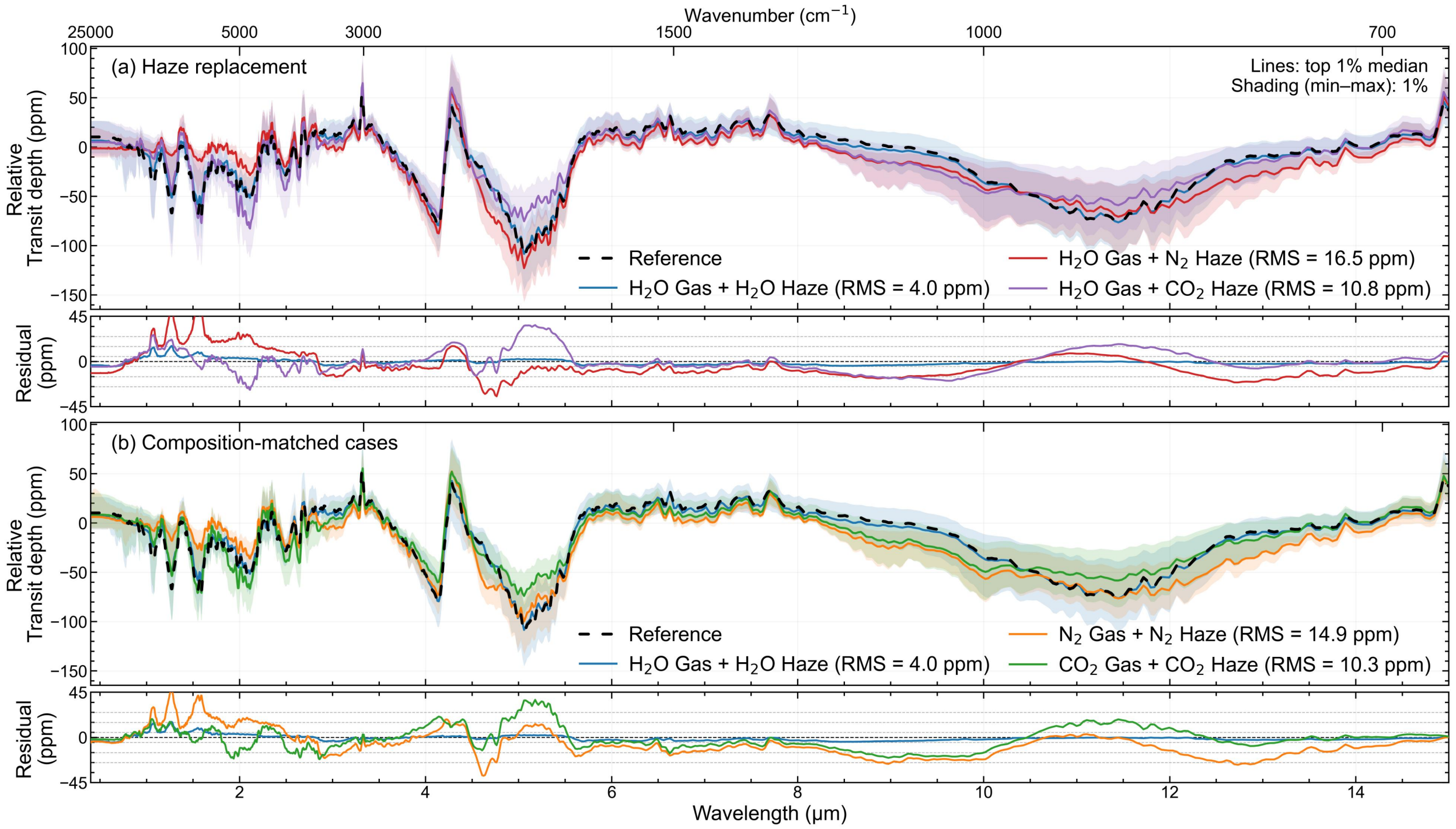

**Fig. 6. Median spectra of the best-fitting synthetic models for different haze-atmosphere scenarios.** Dashed gray curves show the $H_2O$ gas + $H_2O$ haze reference spectrum. Colored curves show the median spectra of the top 1% best models for each scenario. Shaded area show the full

range of transit depths across the top 1% of models for each scenario at each wavelength. Panel a compares haze-mismatch cases in which the atmospheric composition is fixed to the $H_2O$-dominated background but the haze optical constants are replaced by $N_2$- or $CO_2$-rich haze analogues. Panel b compares composition-matched $H_2O$-dominated, $N_2$-dominated and $CO_2$-rich haze-atmosphere regimes. Residual panels show the difference between each median model spectrum and the reference spectrum. The reference-matched $H_2O$ gas + $H_2O$ haze models yield an RMS residual of 4.0 ppm, while replacing the haze optical constants with $N_2$- and $CO_2$-derived values increases the residuals to 16.5 and 10.8 ppm, respectively. The alternative composition-matched $N_2$ gas + $N_2$ haze and $CO_2$ gas + $CO_2$ haze models yield RMS residuals of 14.9 and 10.3 ppm, respectively.

We further examined whether these intrinsic differences remain distinguishable when observational noise is introduced. Figure 7 shows the fractional contribution of each haze-atmosphere scenario to the total non-rejected model set as a function of the assumed Gaussian uncertainty. Over the lower range of assumed uncertainties (below 24 ppm with an offset and 31ppm without an offset), only the reference-matched $H_2O$ gas + $H_2O$ haze grid contributes non-rejected models. A 100% contribution from the reference-matched grid, indicating that no alternative models satisfy the adopted non-rejection criterion, therefore marks the upper limit of observational uncertainty at which the reference scenario remains uniquely distinguishable from the alternatives considered here. At higher uncertainties, the reference-matched grid accounts for the highest fraction among all models, but the fractional contributions does not represent the likelihood-weighted probabilities, and therefore cannot establish the probability of a particular atmospheric interpretation. We repeated the analysis using several additional reference hazy spectra spanning different gas-haze regimes, and found that the selected haze-atmosphere scenarios are distinguishable with other models at similar level of precision (20-30 ppm), suggesting that this behavior is independent of the choice of reference spectra. In addition, the offset and no-offset comparison demonstrates that allowing a wavelength-independent offset broadens the range of acceptable models, whereas the no-offset analysis provides greater discriminatory power by retaining the absolute transit-depth constraint. Future observational improvements, for example through joint HST-JWST analyses (Lothringer et al. 2026), may better constrain the continuum level and atmospheric scale height, enabling no-offset analyses and allowing spectra with uncertainties over 30 ppm to retain meaningful discriminatory power.

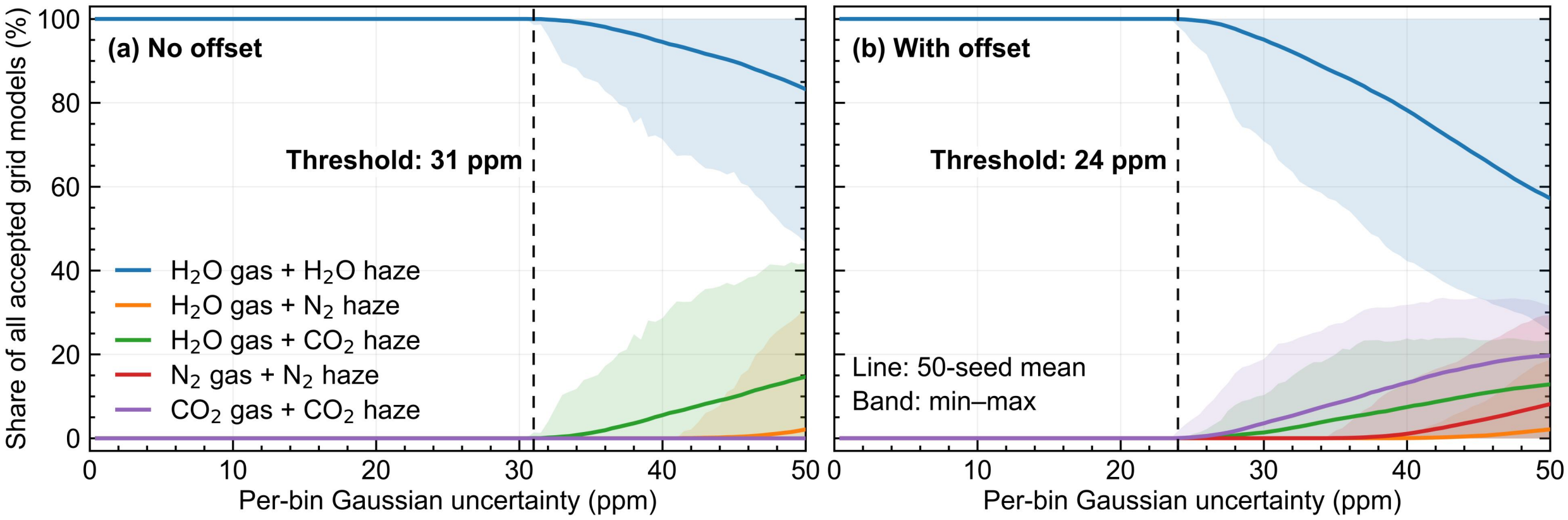

**Fig. 7. Dependence of the non-rejected haze-atmosphere model distribution on observational precision.** Curves show the fraction of all non-rejected models contributed by each scenario when fitting synthetic observations generated from the reference $H_2O$ gas + $H_2O$ haze spectrum. Panel (a) shows results without a wavelength-independent offset, whereas panel (b) allows a fitted offset. Solid curves represent the mean across 50 independent Gaussian-noise realizations, and shaded regions indicate the corresponding minimum-to-maximum range. Vertical dashed lines mark the first sampled uncertainty at which a non-reference scenario contributes non-rejected models. The first alternative scenarios enter the non-rejected set at 31 ppm without an offset and 24 ppm when a wavelength-independent offset is allowed. As the assumed uncertainty increases, the contributions from alternative haze-atmosphere scenarios progressively expand, while the share of reference-matched models decreases. At 50 ppm, the reference-matched scenario remains the largest contributor, accounting for approximately 83% of non-rejected models without an offset and 57% when an offset is allowed.

## Discussion and implications

Observations with JWST and earlier facilities increasingly indicate that photochemical hazes are widespread in exoplanet atmospheres, from hot Jupiters to sub-Neptunes (e.g., Kreidberg et al. 2014; Sing et al. 2016; Roy et al. 2025), where they can flatten transit spectra and obscure molecular bands. For terrestrial exoplanets, diverse and often metal-rich secondary atmospheres are expected to produce compositionally distinct photochemical hazes. Their optical properties may therefore become a first-order control on atmospheric observability by introducing wavelength-dependent spectral modulation and muting molecular features even at modest haze loadings. A key limitation in current haze treatments, however, is that optical properties are often extrapolated from Titan-like or otherwise composition-mismatched analogues (Morley et al. 2015; Lustig-Yaeger et al. 2019; Ranjan et al. 2025), even though haze formation pathways and particle composition are strongly sensitive to the bulk atmospheric composition and redox state (Wang et al. 2026). By quantifying optical constants for hazes produced in $H_2O$- and $N_2$-dominated secondary atmospheres and benchmarking them against published analogues from similar and contrasting regimes, we demonstrate that composition-dependent haze optical properties propagate into observable and potentially measurable differences in transit spectra of terrestrial atmospheres. Within a given compositional type, haze-informed spectra preserve broadly consistent features across independent laboratory datasets, whereas changes in atmospheric regime can alter extinction strength and generate local haze-driven structures, including possible diagnostic differences near 4.5-4.6 μm. These results establish that haze optical constants are not universal opacity sources, but composition-dependent properties that must be constrained within their formation regimes. By linking laboratory-derived haze optical properties to observable spectral characteristics, we show that composition-matched haze optical constants are essential for interpreting hazy terrestrial atmospheres.

The comparison with the current JWST spectrum of TRAPPIST-1e provides a realistic benchmark for applying haze-informed interpretation to temperate terrestrial planets. Composition-specific haze models can be constructed in a physically motivated way, but current observations remain limited by multiple sources of uncertainty, including stellar contamination (e.g., Lim et al. 2023; Radica et al. 2025; Espinoza et al. 2025), the number of limited transits relative to the observing requirements (Lustig-Yaeger et al. 2019), and uncertainties associated with the baseline treatments (Espinoza et al. 2025; Allen et al. 2026). Consequently, subtle spectral structures in the current observed data cannot yet be uniquely attributed to molecular absorption, haze-induced opacity effects, or residual instrumental and stellar systematics. Rather than diminishing the diagnostic value of laboratory-derived haze optical constants, this ambiguity highlights the need for observations precise enough to resolve the spectral differences introduced by different haze optical properties and atmospheric regimes. The key question is therefore no longer whether haze optical properties influence terrestrial exoplanet spectra, but the level of observational precision that is required for these signatures to discriminate among different atmosphere-haze scenarios.

Our results demonstrate that compositionally distinct hazes can exhibit substantially different optical properties, producing wavelength-dependent spectral signatures that carry information about their atmospheric formation environments. Physically and chemically consistent haze properties are therefore not simply an improvement to opacity modeling, but an essential link between atmospheric chemistry and the spectra used to infer planetary composition. Our controlled synthetic experiments further show that, at $R = 300$, uncertainties of approximately 31 ppm without an offset and 24 ppm with an offset represent the upper transition levels for distinguishing the selected compositionally distinct haze-atmosphere scenarios. Although achieving this level of precision may remain challenging for terrestrial exoplanets, it may be more accessible for sub-Neptunes and giant planets, whose more extended, often $H_2$-rich atmospheres produce larger transmission signals (e.g., Morley et al. 2013; Lavvas & Koskinen 2017; He et al. 2018; Hörst et al. 2018; Gao et al. 2020). For some of these planets, existing observations may already provide sufficient sensitivity to probe haze-dependent spectral differences. With further improvements in observational precision by next-generation observatories, including HWO, LIFE, and other future large-aperture facilities, localized spectral features associated with distinct haze optical properties could provide additional constraints on atmospheric composition and haze formation conditions, complementary to conventional molecular absorption signatures.

Given that the atmospheric compositions examined here represent distinct end-members, future laboratory investigation should systematically examine haze-forming chemistry across a broader range of representative atmospheric compositions, particularly poorly explored regimes such as sulfur-containing atmospheres, and characterize haze production yields, particle size distributions, and chemical compositions. With such laboratory constraints, atmospheric retrievals should evaluate chemically consistent atmosphere-haze scenarios to ensure the interpretive robustness of atmospheric characterization. Such an approach would move haze from a largely prescribed source of spectral muting toward an active component of atmospheric characterization, enabling its optical signatures to provide additional information about the chemistry and formation conditions of exoplanetary atmospheres.

## Acknowledgments

The authors gratefully acknowledge the support from the National Natural Science Foundation of China (42475132). S.E.M. is supported by NASA through the NASA Hubble Fellowship grant HST-HF2-51563 awarded by the Space Telescope Science Institute, which is operated by the Association of Universities for Research in Astronomy, Inc., for NASA, under contract NAS5-26555. V. Vuitton acknowledges support from the French National Research Agency in the framework of the “Investissements d’Avenir” program (ANR-15-IDEX-02), through the funding of the Origin of Life project of the Université Grenoble Alpes and the French Space Agency (CNES) under their “Exobiologie, Exoplanètes et Protection Planétaire” program.